\pdfoutput=1

\documentclass[twocolumn,tighten]{openjournal}

\usepackage{xcolor}
\usepackage[utf8]{inputenc}
\usepackage[english]{babel}

\usepackage{hyperref}
\hypersetup{
    unicode,
    colorlinks=true,
    linkcolor=linkcolor,
    citecolor=linkcolor,
    filecolor=linkcolor,
    urlcolor=linkcolor,
}
\usepackage{color}
\definecolor{linkcolor}{rgb}{0.0,0.3,0.5}
\usepackage{orcidlink}
\usepackage{booktabs}

\newcommand{\kms}{km\,s$^{-1}$}
\newcommand{\mgii}{Mg\,{\sc ii}}
\newcommand{\oiii}{O\,{\sc iii}}
\newcommand{\Wr}{W_{\rm r}(2796)}
\newcommand{\zvar}{z}
\newcommand{\tabnote}[1]{\par\vspace{3pt}\begin{minipage}{\linewidth}\footnotesize\textsc{Note.} --- #1\end{minipage}}

\makeatletter\def\frontmatter@above@affiliation{\vspace*{2mm}}\makeatother
\begin{document}
\title{Quasars probing Little Red Dots:\\
no strong \mgii\ absorption 56\,kpc from a broad-line AGN at $\zvar=4.7$}
\shorttitle{Quasars probing Little Red Dots}

\author{\mbox{Emanuele~Paolo~Farina\textsuperscript{1,2}\orcidlink{0000-0002-6822-2254}\kern-0.25em},
\mbox{Silvia~Onorato\textsuperscript{1}\orcidlink{0009-0009-1715-4157}\kern-0.25em},
\mbox{Roberto~Decarli\textsuperscript{2}\orcidlink{0000-0002-2662-8803}\kern-0.25em},
\mbox{Anniek~J.~Gloudemans\textsuperscript{3}\orcidlink{0009-0009-8274-441X}\kern-0.25em},
\mbox{Thales~A.~Gutcke\textsuperscript{4}\orcidlink{0000-0001-6179-7701}\kern-0.25em},
\mbox{Xiaojing~Lin\textsuperscript{5,6}\orcidlink{0000-0001-6052-4234}\kern-0.25em},
\mbox{Federica~Loiacono\textsuperscript{2}\orcidlink{0000-0002-8858-6784}\kern-0.25em},
\mbox{Hyewon~Suh\textsuperscript{1}\orcidlink{0000-0002-2536-1633}\kern-0.25em},
\mbox{Feige~Wang\textsuperscript{7}\orcidlink{0000-0002-7633-431X}\kern-0.25em},
and \mbox{Jinyi~Yang\textsuperscript{7}\orcidlink{0000-0001-5287-4242}\kern-0.25em}}
\email{emanuele.paolo.farina@gmail.com}
\affiliation{\textsuperscript{1}International Gemini Observatory/NSF NOIRLab, 670 N. A'ohoku Place, Hilo, HI 96720, USA\\
\textsuperscript{2}INAF -- Osservatorio di Astrofisica e Scienza dello Spazio di Bologna, via Gobetti 93/3, I-40129, Bologna, Italy\\
\textsuperscript{3}NSF NOIRLab, 670 N. A'ohoku Place, Hilo, HI 96720, USA\\
\textsuperscript{4}Institute for Astronomy, University of Hawaii, 2680 Woodlawn Drive, Honolulu, HI 96822, USA\\
\textsuperscript{5}Department of Astronomy, Tsinghua University, Beijing 100084, China\\
\textsuperscript{6}Steward Observatory, University of Arizona, 933 N Cherry Ave, Tucson, AZ 85721, USA\\
\textsuperscript{7}Department of Astronomy, University of Michigan, Ann Arbor, MI 48109, USA}

\begin{abstract}
    JWST has uncovered an abundant population of compact, red, broad-line sources at $z\gtrsim4$, the so-called ``little red dots'' (LRDs), whose nature and host halos remain debated. Their cool circumgalactic medium probes these halos independently of what powers the compact cores, but has not yet been studied in absorption. We present the first absorption-line constraints on the cool circumgalactic medium of LRDs, searching for \mgii\ absorption around the broad-H$\alpha$ emitters (used as a proxy for LRDs) found with JWST/NIRCam slitless spectroscopy in the fields of $z>6$ quasars by the ASPIRE and EIGER surveys, using archival near-infrared spectra of the background quasars. The closest projected target, J2232P2930-BHAE-3, a confirmed LRD at $z=4.706$, lies 56\,pkpc from the sightline to the $z=6.666$ quasar J2232+2930. We detect no \mgii\ absorption, with a $2\sigma$ upper limit of 0.21\,\AA. None of the other broad-H$\alpha$ emitters, all at separations $>100$\,pkpc, shows absorption. Although based on a single sightline, this limit appears to rule out the strong absorption seen around massive galaxies in $z\approx4$--4.5 protogroups, but not the 0.02--$\sim$0.2\,\AA\ expected for coeval star-forming galaxies.
\end{abstract}


\maketitle

\section{Introduction}

Although \citet{Kant1755} correctly anticipated the extragalactic nature of the nebulae, his concept of \textit{island universes} \citep{vonHumboldt1850} implied that galaxies are isolated systems.
This view has been profoundly revised in the current paradigm of galaxy formation \citep{White1978, Bond1996}, in which galaxies are interconnected through the so-called cosmic web.
In this picture, the circumgalactic medium (CGM), the extended, multiphase gaseous envelope at the interface between the interstellar and intergalactic media, plays a central role in galaxy evolution.
It is here that gas accreted from the intergalactic medium is processed before fueling future star formation, and where gas, metals, and energy expelled by stellar and active galactic nucleus (AGN) feedback are deposited and recycled \citep{Tumlinson2017}.
The cool ($T\sim10^4$\,K), metal-enriched phase of the CGM therefore preserves a record of the cumulative enrichment and feedback history of its host halo.
Because of its low density, its properties have traditionally been inferred from the absorption features it imprints on the spectra of bright background quasars \citep{Bahcall1969}.
In particular, the \mgii\ doublet has been the workhorse for such studies around galaxies, AGN, and quasars at intermediate redshift ($0.3\lesssim z\lesssim2.5$) \citep[e.g.,][]{Bergeron1986, Nielsen2013, Farina2013, Farina2014, Lau2016, Dutta2020, Chang2026}.
The advent of JWST/NIRCam wide-field slitless spectroscopy \citep[WFSS,][]{Rieke2023} has opened a new avenue for extending these studies to $z>4$, by delivering spectroscopic redshift surveys of galaxies in the fields of bright $z>6$ quasars, such as the Emission-line galaxies and Intergalactic Gas in the Epoch of Reionization \citep[EIGER;][]{Kashino2023} and A SPectroscopic survey of biased halos In the Reionization Era \citep[ASPIRE;][]{Wang2023, Wang2026} surveys.
For instance, a study of emission-line galaxies in the field of the $z\sim6.3$ quasar J0100$+$2802 revealed that the strength of \mgii\ absorption declines steeply with impact parameter normalized by the virial radius, that the gas distribution is patchy, and that the strongest absorbers are associated with massive galaxies residing in protogroups \citep{Bordoloi2024}.

The same NIRCam WFSS data have also revealed a population of compact sources at $z\gtrsim4$ with red rest-frame optical continua, blue ultraviolet slopes, and broad Balmer emission lines, dubbed ``little red dots'' \citep[LRDs; e.g.,][see also \citealt{Kocevski2023, Greene2024, Labbe2025}]{Matthee2024, Lin2024}.
Their number densities exceed extrapolations of the quasar luminosity function by one to two orders of magnitude, and, if the broad lines trace virialized gas around black holes, they would host black holes with $M_{\rm BH}\sim10^{6}$--$10^{8}\,M_\odot$.
Whether their light is dominated by accretion, by compact star formation, or by dense gas enshrouding a black hole remains debated, as does the nature of the halos in which they reside.
Their high abundance implies that LRDs cannot occupy the massive halos that host comparably luminous UV-selected quasars \citep[$M_{\rm h}\gtrsim10^{12}\,M_\odot$]{Huang2026}, and that they may instead reside in halos of $M_{\rm h}\approx10^{11}$--$10^{11.5}\,M_\odot$ at $z\approx6$ \citep{Pizzati2025}.
Conversely, the overdensity of galaxies around a luminous LRD at $z=7.3$ suggests a minimum halo mass of $\log(M_{\rm h,min}/M_\odot)=12.0^{+0.8}_{-1.0}$, comparable to that of UV-luminous quasars \citep{Schindler2025}.
Studying the CGM of these puzzling sources can provide an additional, independent constraint on their origin.
Since LRDs are also found in the same quasar fields in which the CGM of star-forming galaxies has been mapped at similar redshifts \citep{Bordoloi2024}, a direct comparison is possible.
Naively, if LRDs inhabit halos similar to those of coeval star-forming galaxies, their CGM should show comparable \mgii\ absorption, whereas lower-mass or recently assembled halos should host a comparatively metal-poor CGM.
To our knowledge, no absorption-line constraints on the CGM of LRDs exist to date.
In this paper, we present the first such study, using sensitive archival near-infrared spectroscopy of the background quasars in the ASPIRE and EIGER fields.
We adopt a flat $\Lambda$CDM cosmology with $H_0=70$\,\kms\,Mpc$^{-1}$ and $\Omega_{\rm m}=0.3$, and all distances are given in physical (proper) units.
All magnitudes are quoted in the AB system \citep{Oke1974, Oke1983}.

\section{Data}

In the following, we consider broad-H$\alpha$ emitters (BHAEs) selected from JWST slitless spectroscopy as a practical proxy for LRDs.
Although not every broad-line AGN exhibits LRD colors \citep{Harikane2023}, \citet{Greene2024} showed that $\sim$60\% of compact red sources display broad H$\alpha$ emission, and \citet{Kocevski2025} confirmed the presence of an AGN in $\sim$71\% of LRDs brighter than $F444W=26.5$\,mag.
We stress that J2232P2930-BHAE-3, the BHAE closest to a quasar sightline, is a \textit{bona fide} LRD in terms of both its spectral energy distribution and its morphology (\autoref{sec:J2232P2930BHAE3}; see also \citealt{Lin2024}).

\subsection{Broad-line emitters in quasar fields}\label{sec:bhae}

We use the BHAEs identified in two JWST/NIRCam F356W WFSS surveys of $z>6$ quasar fields.
ASPIRE (JWST GO \#2078) observed 25 quasar fields at $6.5<z<6.8$ \citep{Wang2026}, in which \citet{Lin2024} identified 16 compact, red BHAEs at $z=4.06$--5.04.
EIGER (JWST GTO \#1243) observed six quasar fields at $z\approx6$--7 \citep{Kashino2023}. In four of these (J0100$+$2802, J0148$+$0600, J1120$+$0641, and J1148$+$5251), \citet{Matthee2024} identified 12 BHAEs at $z=4.16$--5.02, and \citet{Loiacono2025, Loiacono2026} identified five additional broad-line emitters at $z=2.33$--4.50 in the J1030$+$0524 field. For comparison, we also consider the classical (non-LRD) broad-line AGN at $z\approx2$ identified in the EIGER fields by \citet{Kapoor2026}, three of which lie within 500\,pkpc of a quasar sightline.
For this analysis, we restrict our study to BHAE--quasar pairs with projected separations $b<500$\,pkpc, yielding nine pairs in ASPIRE and four in EIGER (\autoref{tab}).
The redshifts, measured from H$\alpha$, have formal uncertainties of $\lesssim40$\,\kms\ \citep{Lin2024, Loiacono2026}.

\subsection{Quasar spectra}\label{sec:spec}

\textit{J2232$+$2930} ($z=6.666$, $J_{\rm AB}=20.46$\,mag) -- We used the reduced, telluric-corrected and coadded spectrum released by \citet{Onorato2025}, which combines 4800\,s of GNIRS \citep{Elias2006} with 14\,400\,s of X-shooter \citep{Vernet2011}, resampled onto a common grid of $\approx90$\,\kms\ per pixel. At the wavelength of the \mgii\ doublet of J2232P2930-BHAE-3 (1.596\,$\mu$m), redward of the quasar Ly$\alpha$ forest, the signal-to-noise ratio (S/N) is $\approx8$ per 100\,\kms, with substantial variation between sky lines.

\textit{ULAS~J0148$+$0600} ($z=5.977$, $J_{\rm AB}=19.11$\,mag) and \textit{SDSS~J1030$+$0524} ($z=6.304$, $J_{\rm AB}=19.87$\,mag) -- We used the flux-calibrated X-shooter spectra publicly released by XQR-30 \citep{DOdorico2023}, with 11.0 and 7.1\,h of NIR integration, respectively, combined and rebinned to 50\,\kms\ per pixel. At the \mgii\ wavelengths of the BHAEs (1.57--1.68\,$\mu$m for J0148$+$0600 and 1.54\,$\mu$m for J1030$+$0524), the S/N is $\approx230$--280 and $\approx80$ per 100\,\kms, respectively.

\textit{SDSS~J1148$+$5251} ($z=6.419$, $J_{\rm AB}=19.11$\,mag) -- We used the public Gemini/GNIRS spectrum of \citet{Shen2019}, taken in cross-dispersed mode covering 0.85--2.5\,$\mu$m at $R\sim650$ (FWHM\,$\approx460$\,\kms). The released spectrum is sampled at $\approx86$\,\kms\ per pixel and reaches S/N\,$\approx30$ per 100\,\kms\ at the \mgii\ wavelength of J1148-18404 (1.681\,$\mu$m).

J0229$-$0808 was observed for 2\,h with Magellan/FIRE \citep{Belladitta2025}, but this spectrum is not publicly available and is considerably shallower than those above. We therefore exclude J0229M0808-BHAE-1.

\begin{figure*}
\centering
\includegraphics[width=0.47\textwidth]{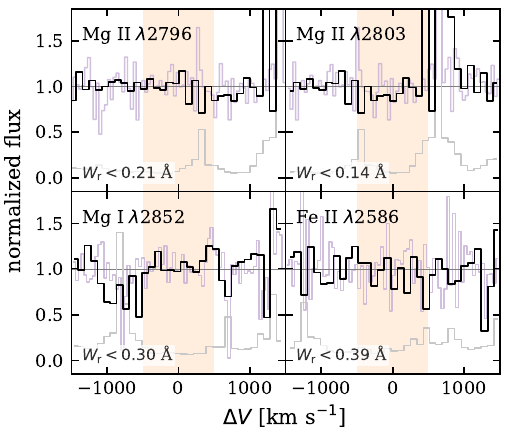}\hfill
\includegraphics[width=0.47\textwidth]{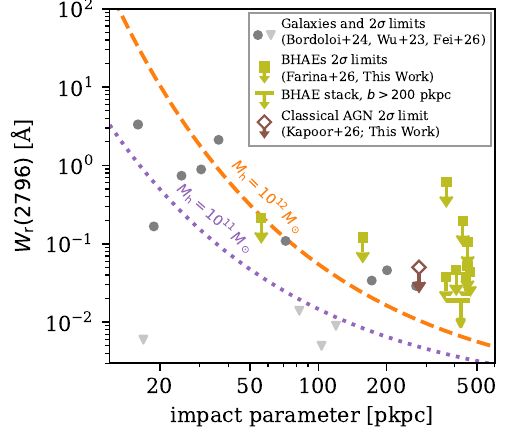}
\caption{\textit{Left:} Normalized spectrum of J2232+2930 (black; $1\sigma$ error in grey) at the expected positions of \mgii, Mg\,{\sc i} and Fe\,{\sc ii} absorption at the redshift of J2232P2930-BHAE-3 ($b=56$\,pkpc). The orange band marks the $\pm500$\,\kms\ search window. Each panel gives the $2\sigma$ upper limit on the rest-frame equivalent width of that line. The light purple histogram shows, for comparison, the X-shooter-only spectrum rebinned to $\approx40$\,\kms. \textit{Right:} \mgii\ equivalent width versus impact parameter. Green squares are $2\sigma$ upper limits for the BHAEs in the ASPIRE \citep{Lin2024} and EIGER \citep{Matthee2024, Loiacono2026} fields; the horizontal bar shows the $2\sigma$ limit (0.019\,\AA) from the stack of the eight BHAEs at $b>200$\,pkpc, with the arrow at their mean separation (425\,pkpc). The open brown diamond is the $2\sigma$ limit for a classical (non-LRD) broad-line AGN \citep{Kapoor2026}. Grey points and triangles are detections and $2\sigma$ limits around galaxies at $2.3<z<6.3$ from EIGER \citep{Bordoloi2024} and the absorber-selected galaxies at $z=5.428$ toward J0305$-$3150 \citep[25\,pkpc;][]{Wu2023} and at $z=7.03$ \citep[16\,kpc;][]{Fei2026}. The purple dotted and orange dashed curves show the absorption strength radial profile from \citet{Bordoloi2024} evaluated at $z=4.7$ for halo masses of $10^{11}$ and $10^{12}\,M_\odot$, respectively.}
\label{fig:specwb}
\end{figure*}

\section{Method}\label{sec:method}

We normalized each spectrum with a running median over $\approx3700$\,\kms\ (41 pixels for J2232+2930, and the corresponding number of pixels for the other spectra), masking telluric bands and bad pixels. We then modelled the \mgii\,$\lambda\lambda$2796,2803 doublet as two Gaussians with a fiducial common width of FWHM\,$=250$\,\kms\ (which combines the typical widths of high-$z$ \mgii\ absorbers with the resolution of the coadded spectra) and a $\lambda2796/\lambda2803$ ratio of 1.5. The rest-frame equivalent width $\Wr$ and its uncertainty follow from a weighted linear fit of the template amplitude.
To account for correlated noise, continuum errors and residuals from sky subtraction, we scanned the template across all clean wavelengths of each spectrum and rescaled the errors so that the distribution of the resulting S/N has unit dispersion (normalized median absolute deviation). For J2232+2930 this increases the formal errors by a factor of 1.12. The search window is $\pm500$\,\kms\ around the BHAE redshift, which encloses the bulk of \mgii\ absorption around $z>4$ galaxies \citep{Bordoloi2024}. Finally, we quantified completeness by injecting doublets of known $\Wr$ at random velocities within $\pm300$\,\kms\ of the BHAE redshift and recovering them with the same procedure.

\section{Results}
\subsection{J2232P2930-BHAE-3 at 56 kpc} \label{sec:J2232P2930BHAE3}

J2232P2930-BHAE-3 ($z=4.7061\pm0.0003$) lies $8\farcs7$ from the quasar J2232+2930, corresponding to $b=56$\,pkpc. It has $M_{\rm BH}\approx10^{7.3}\,M_\odot$, $L_{\rm bol}\approx10^{44.7}$\,erg\,s$^{-1}$, a UV slope $\beta_{\rm UV}=-1.2\pm0.5$ and an optical slope $\beta_{\rm opt}=0.5\pm0.4$ \citep{Lin2024}, i.e.\ the V-shaped continuum typical of LRDs. Together with its compact morphology, this satisfies the LRD selection criteria of \citet{Kocevski2025}, $\beta_{\rm opt}>0$ and $\beta_{\rm UV}<-0.37$ \citep[see also][]{Labbe2025}. The next closest BHAE is the EIGER object J1148-18404 ($z=5.011$) at 157\,pkpc from J1148+5251; all other BHAEs lie at $b\geq311$\,pkpc.

We formally measure $\Wr=0.14\pm0.11$\,\AA\ at the J2232P2930-BHAE-3 redshift, i.e.\ no significant absorption (\autoref{fig:specwb}, left). The $2\sigma$ upper limit is $\Wr<0.21$\,\AA. Varying the assumed line width between 150 and 400\,\kms\ and the doublet ratio between 1 (saturated) and 2 (optically thin) gives limits of 0.13--0.30\,\AA. Changing the continuum window from 25 to 81 pixels gives 0.19--0.24\,\AA. The X-shooter NIR data alone \citep{Onorato2025}, analysed at their native sampling of 13.5\,\kms\ per pixel, give a consistent $\Wr=-0.05\pm0.11$\,\AA\ ($<0.22$\,\AA) for the fiducial template, and $<0.14$\,\AA\ for absorption 100\,\kms\ wide. No feature within $\pm500$\,\kms\ exceeds S/N\,$=1.5$. Injected doublets are recovered at $>2\sigma$ in 30\%, 62\%, 73\%, 84\% and 91\% of trials for $\Wr=0.1$, 0.15, 0.2, 0.3 and 0.4\,\AA, respectively, so absorption with $\Wr\gtrsim0.4$\,\AA\ would have been detected in $\approx90$\% of cases. In blank positions along the full spectrum, 5\% of trials exceed $2\sigma$ (including real intervening absorbers), consistent with Gaussian statistics. We also find no Mg\,{\sc i}\,$\lambda2852$ ($<0.30$\,\AA, $2\sigma$) or Fe\,{\sc ii}\,$\lambda2586$ ($<0.39$\,\AA); Fe\,{\sc ii}\,$\lambda2600$ falls on a strong telluric feature and is only weakly constrained ($<0.81$\,\AA).

\subsection{BHAEs at larger impact parameters}

Toward J1148+5251, the \mgii\ doublet of J1148-18404 ($b=157$\,pkpc) falls at 1.681\,$\mu$m, in a clean part of the $H$ band. We formally measure $\Wr=+0.015\pm0.060$\,\AA, a $2\sigma$ upper limit of 0.12\,\AA\ (0.09--0.16\,\AA\ for template widths of 460--600\,\kms, doublet ratios of 1--2 and continuum windows of 25--81 pixels), with no feature above S/N\,$=1.8$ within $\pm500$\,\kms.

Among the other ASPIRE BHAEs within 500\,pkpc, \mgii\ is measurable for five objects at $b=366$--466\,pkpc; for two it falls in a telluric gap. Toward J1030+0524 we measure $\Wr=+0.009\pm0.053$\,\AA\ ($<0.11$\,\AA) for the LRD J1030-8511 (456\,pkpc; \citealt{Loiacono2026}). Toward J0148+0600 we measure $\Wr=+0.004\pm0.019$\,\AA\ for J0148-4214 (448\,pkpc) and $+0.013\pm0.026$\,\AA\ for J0148-12884 (455\,pkpc). At the high S/N of this spectrum the blind-scan rescaling is large (a factor of 3.9), reflecting continuum structure rather than photon noise, and the $2\sigma$ limits range from 0.03 to 0.07\,\AA\ for continuum windows of 41--121 pixels. The same holds for the XQR-30 spectrum of J0100+2802: at the redshifts of the EIGER galaxies our formal errors (2--3\,m\AA) match the photon-noise limits of \citet{Bordoloi2024}, but the blind scan shows the true scatter to be 4--9 times larger, so our limits from high-S/N spectra are conservative by comparison. Of the three classical AGN of \citet{Kapoor2026} within 500\,pkpc, J0148-15902 (278\,pkpc, $z=2.178$) shows no absorption ($\Wr=-0.011\pm0.025$\,\AA, $<0.050$\,\AA), while for J0148-18339 (131\,pkpc) and J1030-3646 (271\,pkpc; J1030\_9732 in \citealt{Kapoor2026}) \mgii\ falls in the telluric band at 0.95\,$\mu$m. The weighted mean of the eight BHAEs at 366--466\,pkpc is $\langle\Wr\rangle=+0.001\pm0.009$\,\AA, a $2\sigma$ upper limit of 0.019\,\AA\ (\autoref{fig:specwb}, right).

\begin{table}
\caption{BHAE--quasar sightline pairs}
\label{tab}
\centering\footnotesize\setlength{\tabcolsep}{3pt}
\begin{tabular}{@{}lccl@{}}
\toprule
BHAE & $z$ & $b$ [pkpc] & $\Wr$ ($2\sigma$) [\AA] \\
\midrule
J2232P2930-BHAE-3 & 4.706 & 56 & $<0.214$ \\
J0229M0808-BHAE-1 & 4.365 & 311 & not pub.\ available \\
J0224M4711-BHAE-1 & 4.064 & 346 & telluric gap \\
J1526M2050-BHAE-3 & 4.875 & 366 & $<0.038$ \\
J2232P2930-BHAE-2 & 4.469 & 367 & $<0.615$ \\
J2232P2930-BHAE-1 & 4.135 & 371 & telluric gap \\
J2132P1217-BHAE-1 & 4.925 & 406 & $<0.047$ \\
J0910M0414-BHAE-1 & 4.910 & 434 & $<0.196$ \\
J0923P0402-BHAE-1 & 4.869 & 466 & $<0.045$ \\
\midrule
J1148-18404 & 5.011 & 157 & $<0.120$ \\
J0148-4214 & 5.019 & 448 & $<0.039$ \\
J0148-12884 & 4.602 & 455 & $<0.053$ \\
J1030-8511 & 4.497 & 456 & $<0.106$ \\
\midrule
J0148-18339\tablenotemark{a} & 2.400 & 131 & telluric gap \\
J1030-3646\tablenotemark{a} & 2.410 & 271 & telluric gap \\
J0148-15902\tablenotemark{a} & 2.178 & 278 & $<0.050$ \\
\bottomrule
\end{tabular}
\tabnote{Pairs with $b<500$\,pkpc in the ASPIRE (top) and EIGER (middle) fields; the bottom block lists classical AGN for comparison. The last column gives $2\sigma$ upper limits on $\Wr$ within $\pm500$\,\kms\ of the BHAE redshift.\\[2pt]
$^{\rm a}$Classical (non-LRD) broad-line AGN at $z\approx2$ from \citet{Kapoor2026}, selected via broad He\,{\sc i} and/or Pa$\gamma$ and classified as non-LRDs from their spectro-photometric and morphological properties \citep{Kapoor2026, Loiacono2026}.}
\end{table}

\section{Discussion}\label{sec:disc}

We compare our non-detections with the EIGER survey, which measured \mgii\ around 29 emission-line galaxies at $2.3<z<6.3$ along the J0100+2802 sightline \citep{Bordoloi2024}. The strongest absorbers ($\Wr=0.9$--2.1\,\AA) lie 30--50\,kpc from massive ($M_\ast\sim10^{10}\,M_\odot$) galaxies in $z\approx4.2$--4.5 protogroups. Strong absorption also occurs around less massive galaxies at $z>5$: \citet{Wu2023} found $\Wr=0.74\pm0.10$\,\AA\ at 25\,pkpc from an [O\,{\sc iii}] emitter with $M_\ast\approx10^{8.8}\,M_\odot$ in an overdense ASPIRE field, although that system was selected by its absorption. Similarly, \citet{Zou2025} associated a pair of very strong ($\Wr>2$\,\AA) absorbers at $z\approx4.87$ with Ly$\alpha$ emitters $\approx200$\,kpc away, in an overdense structure, and \citet{Fei2026} found the strongest absorber known at $z>6$ ($\Wr=3.3$\,\AA) only 16\,kpc from a heavily dust-obscured starburst galaxy at $z=7.03$, with kinematics suggesting an outflow. Our limit excludes absorption of this strength around J2232P2930-BHAE-3.

For typical galaxies, the absorption radial profile, $\log\Wr[\mbox{m\AA}]=2.403\,(R/R_{200})^{-0.52}$ fitted by \citet{Bordoloi2024}, predicts $\Wr\approx0.02$, 0.04, 0.09 and $\sim$0.2\,\AA\ at $b=56$\,kpc and $z=4.7$ for halo masses of $10^{10.5}$, $10^{11}$, $10^{11.5}$ and $10^{12}\,M_\odot$ ($R_{200}=17$, 25, 37 and 54\,kpc); the fit that includes non-detections gives values about 1.6 times lower. Only the most massive case reaches our limit (\autoref{fig:specwb}, right). Statistical models of the cosmic evolution of the \mgii\ equivalent-width profile predict that cool, enriched gas is most extended around $z\approx6$--8, with the outer layers of halos traced by weak ($\Wr\lesssim0.3$\,\AA) absorption \citep{LopezKrogager2025}. The halo masses suggested for LRDs by their abundance, $\approx10^{11}$--$10^{11.5}\,M_\odot$ \citep{Pizzati2025}, predict 0.04--0.09\,\AA, a factor of 2--5 below our limit. Moreover, \mgii\ absorption is patchy: \citet{Bordoloi2024} find no absorption around several galaxies within 120\,kpc, and \citet{Sebastian2026} find no \mgii\ absorber within the virial radius of any of the Ly$\alpha$ emitters in three $z\sim6$ quasar fields at $3.4<z<5.8$, so a single sightline cannot constrain a covering fraction, and even a $10^{12}\,M_\odot$ halo cannot be excluded. At 157\,kpc the profile predicts $\Wr\lesssim0.02$\,\AA\ even for a $10^{12}\,M_\odot$ halo, and at 366--466\,kpc less still, consistent with the non-detections there.

At $z\sim1$, \mgii\ absorption is on average five times stronger, and its covering fraction within twice the virial radius three times higher, around galaxy groups than around isolated galaxies \citep{Dutta2020}, and at fixed stellar mass it is stronger around galaxies with higher star formation rates \citep{Chen2025}; similarly, galaxy-associated low-ionization absorbers at $z\sim6$ lie beyond the virial radii of individual galaxies and trace overdense environments \citep{Higginson2026}. The non-detection therefore fits more naturally an LRD population that does not reside in rich groups.

\section{Conclusions}

We present the first absorption-line constraints on the cool CGM of LRDs. Toward the closest pair, J2232P2930-BHAE-3 at $b=56$\,pkpc, we find no \mgii\ absorption ($\Wr<0.21$\,\AA, $2\sigma$). None of the other nine BHAEs with usable spectra, at 157--466\,pkpc, shows absorption, and the eight at 366--466\,pkpc have a mean of $+0.001\pm0.009$\,\AA.
For this sightline, the limit excludes strong absorption similar to that found around massive galaxies in $z\approx4$--4.5 protogroups, but not the 0.02--$\sim$0.2\,\AA\ expected for star-forming galaxies in $10^{10.5}$--$10^{12}\,M_\odot$ halos, including the $\approx10^{11}$--$10^{11.5}\,M_\odot$ suggested for LRDs by their abundance.
Our limits therefore suggest that J2232P2930-BHAE-3 does not reside in a gas-rich, metal-enriched protogroup halo, but leave open whether LRD halos resemble those of typical coeval galaxies or are comparatively pristine. This distinction bears directly on the nature of LRDs: low-mass halos or short star formation histories would leave little enriched gas at $\sim$50\,kpc, whereas LRDs embedded in evolved, feedback-processed halos should show absorption at least as strong as that of star-forming galaxies of similar mass.

\subsection{Forecast for future surveys}

Close projected pairs are rare: broad-line AGN appear at $\sim0.05$ per arcmin$^2$ in WFSS data around $z>6$ quasars \citep{Lin2024}, so a 100\,kpc radius ($\approx15''$ at $z\approx4.5$) contains $\sim0.01$ per sightline, and we found one in the 31 ASPIRE and EIGER fields. A decisive test therefore requires combining WFSS surveys of quasar fields with deep spectroscopy of the sightlines that have close LRD companions. With 8\,m telescopes this is possible only toward exceptionally bright quasars: J0100+2802 is by far the brightest known quasar at $z>6$, but bright quasars at somewhat lower redshift, such as J0306+1853 at $z=5.36$ ($H_{\rm AB}\approx17.1$\,mag; \citealt{Wang2015}), can probe LRDs at $z\approx4$--5 in the same way. For the majority of sightlines, AO-assisted spectroscopy on 30--40\,m class telescopes will be required.

\begin{figure}
\centering\includegraphics[width=\columnwidth]{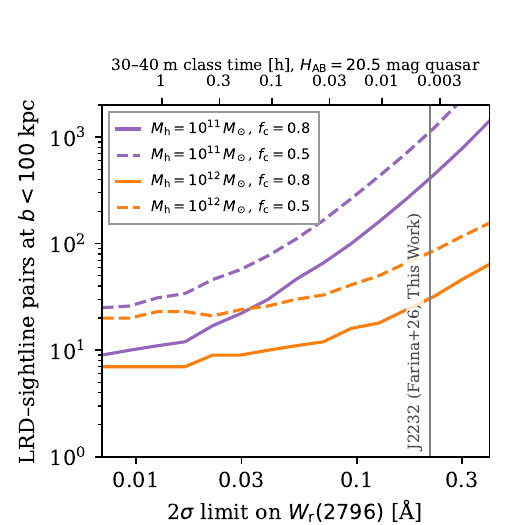}
\caption{Number of LRD--sightline pairs within 100\,kpc required to reject a pristine-halo scenario ($f_{\rm c}=0.1$) at $>3\sigma$ with 80\% probability, if LRD halos follow the \mgii\ absorption profile from \citet{Bordoloi2024} with covering fraction $f_{\rm c}$, as a function of the $2\sigma$ limit on $\Wr$. The top axis gives the corresponding on-source time with a 30--40\,m class telescope (ELT/HARMONI or TMT/IRIS) for a quasar as faint as J2232+2930 ($H_{\rm AB}=20.5$\,mag), neglecting systematics. The vertical line marks the limit reached for J2232+2930 in this work.}
\label{fig:fc}
\end{figure}

We estimate the sample needed to test statistically whether LRDs inhabit enriched halos similar to those of [\oiii] emitters. We draw LRD--sightline pairs uniformly in projected area at $15<b<100$\,kpc, assign \mgii\ absorption from the power-law fit of \citet{Bordoloi2024} for halo masses of $10^{11}$ and $10^{12}\,M_\odot$ (with 0.4\,dex scatter and a covering fraction $f_{\rm c}$, and a 5\% chance of a spurious detection per pair, as measured in \autoref{sec:J2232P2930BHAE3}), and compute the number of pairs needed to reject a ``pristine'' scenario ($f_{\rm c}=0.1$) at $>3\sigma$ in 80\% of realizations of an ``enriched'' one ($f_{\rm c}=0.5$--0.8, bracketing the EIGER survey detection rate within 100\,kpc). At a $2\sigma$ depth of $\sim$0.01--0.03\,\AA, $\approx7$--60 pairs suffice, whereas $\approx30$--1100 would be needed at a depth similar to that reached for J2232+2930 (0.21\,\AA; \autoref{fig:fc}). In other words: depth matters far more than sample size.

Reaching such a depth takes $\approx1$--6\,h of X-shooter time for a quasar as bright as J0100+2802 \citep{DOdorico2023}, but $\sim$300--2500\,h for one as faint as J2232+2930. Scaling instead the published point-source sensitivities of ELT/HARMONI \citep{Neichel2026} and TMT/IRIS \citep{Wright2010, Wright2016}, and assuming absorbers 100\,\kms\ wide, as typical of the narrow components that dominate \mgii\ absorption \citep{Churchill1999, ChurchillVogt2001, Wu2023}, a 30--40\,m class telescope would reach the same depth for such a quasar in $\lesssim2$\,h, before accounting for systematics such as sky and telluric residuals.

\section*{Data availability}

The quasar spectra used in the paper have been made publicly available by \citet{Shen2019}, \citet{DOdorico2023}, and \citet{Onorato2025}.

\section*{Software}

\textsc{Astropy} \citep{Astropy2022},
\textsc{Matplotlib} \citep{Hunter2007},
\textsc{NumPy} \citep{vanderWalt2011, Harris2020},
\textsc{Python} \citep{vanRossum1995, vanRossum2009},
\textsc{SciPy} \citep{Virtanen2020}.

\section*{Acknowledgments}

E.P.F., S.O., and H.S. are supported by the International Gemini Observatory, a program of NSF NOIRLab, which is managed by the Association of Universities for Research in Astronomy (AURA) under a cooperative agreement with the U.S. National Science Foundation, on behalf of the Gemini partnership of Argentina, Brazil, Canada, Chile, the Republic of Korea, and the United States of America.
S.O. acknowledges support from the JWST programs JWST-GO-4056 and JWST-GO-05645 provided by NASA through grants from the Space Telescope Science Institute, which is operated by the Association of Universities for Research in Astronomy, Inc., under NASA contract NAS 5-03127.
Support for T.A.G. on program AR \#11869 was provided by NASA through a grant from the Space Telescope Science Institute, which is operated by the Association of Universities for Research in Astronomy, Inc., under NASA contract NAS 5-03127.
F.L. acknowledges support from the INAF 2023 mini-grant ``Exploiting the powerful capabilities of JWST/NIRSpec to unveil the distant Universe''.
R.D. acknowledges support from the INAF RF 2024 mini-grant ``The interstellar medium at high redshift'' and from the PRORIS 2025 ``COSMOWEBB''.
This work was enabled by observations made from the Gemini North telescope. The scientific community is honored to have the opportunity to conduct astronomical research on Maunakea in Hawai‘i. We recognize and acknowledge the very significant cultural role and reverence of Maunakea to the Kanaka Maoli (Native Hawaiians) community.
During the preparation of this work, the authors used Claude Opus 5.5 (Anthropic, via Claude.ai) to improve the readability and language of the manuscript, and to assist in writing and refining the analysis and plotting code. All AI-assisted text edits, code and figure outputs were thoroughly reviewed, tested against the underlying data, and validated by the authors, who take full responsibility for the scientific content and accuracy of the publication.

\bibliographystyle{apsrev4-1-alpha}
\bibliography{ms}

\end{document}